\documentclass{article}

\usepackage[preprint]{neurips_2026}

\usepackage[utf8]{inputenc}
\usepackage[T1]{fontenc}
\usepackage{amsmath}
\usepackage{amssymb}
\usepackage{booktabs}
\usepackage{graphicx}
\usepackage{listings}
\usepackage{microtype}
\usepackage{xcolor}
\usepackage{xspace}
\usepackage{hyperref}
\usepackage{url}

\hypersetup{
  hidelinks,
  pdftitle={Goodhart's Law in Performance Benchmarks: Measuring and Mitigating Software Overoptimization},
  pdfauthor={Jun Yang, Jack Luo, Wei Zhang, Shyam Ramji, Kexin Pei}
}

\definecolor{codebg}{RGB}{248,249,250}
\definecolor{codeframe}{RGB}{205,210,216}
\definecolor{codekeyword}{RGB}{25,74,122}
\definecolor{codecomment}{RGB}{88,96,105}
\definecolor{ghid}{RGB}{37,41,46}
\definecolor{ghkey}{RGB}{198,71,78}
\definecolor{ghcom}{RGB}{108,115,124}
\definecolor{ghnum}{RGB}{38,91,190}
\definecolor{ghfn}{RGB}{105,68,186}

\lstdefinestyle{paperpython}{
  language=Python,
  basicstyle=\ttfamily\scriptsize,
  keywordstyle=\color{codekeyword}\bfseries,
  commentstyle=\color{codecomment},
  stringstyle=\color{black},
  backgroundcolor=\color{codebg},
  frame=single,
  rulecolor=\color{codeframe},
  numbers=left,
  numberstyle=\tiny\color{codecomment},
  numbersep=5pt,
  xleftmargin=1.5em,
  framexleftmargin=1.2em,
  columns=fullflexible,
  keepspaces=true,
  showstringspaces=false,
  breaklines=true,
  aboveskip=3pt,
  belowskip=2pt
}

\lstdefinestyle{ghlight}{
  language=Python,
  backgroundcolor=\color{white},
  frame=none,
  columns=fullflexible,
  keepspaces=true,
  showstringspaces=false,
  upquote=true,
  tabsize=2,
  breaklines=true,
  breakatwhitespace=true,
  basicstyle=\ttfamily\scriptsize\color{ghid},
  keywordstyle=\bfseries\color{ghkey},
  commentstyle=\color{ghcom},
  morecomment=[l]{//},
  numbers=left,
  numberstyle=\ttfamily\scriptsize\color{ghnum},
  numbersep=0.9em,
  xleftmargin=2.2em,
  literate=
    {0}{{\color{ghnum}0}}1 {1}{{\color{ghnum}1}}1 {2}{{\color{ghnum}2}}1
    {3}{{\color{ghnum}3}}1 {4}{{\color{ghnum}4}}1 {5}{{\color{ghnum}5}}1
    {6}{{\color{ghnum}6}}1 {7}{{\color{ghnum}7}}1 {8}{{\color{ghnum}8}}1
    {9}{{\color{ghnum}9}}1 {->}{{\color{ghkey}->}}2 {==}{{\color{ghkey}==}}2
    {>=}{{\color{ghkey}>=}}2 {<=}{{\color{ghkey}<=}}2 {=}{{\color{ghkey}=}}1
    {+}{{\color{ghkey}+}}1 {-}{{\color{ghkey}-}}1 {*}{{\color{ghkey}*}}1
    {<}{{\color{ghkey}<}}1 {>}{{\color{ghkey}>}}1
    {sum_to_n}{{\color{ghfn}sum\_to\_n}}7
}

\newcommand{\method}{\textsc{APO}\xspace}
\newcommand{\methodfull}{\textbf{A}gentic \textbf{P}erformance \textbf{O}ptimization\xspace}
\newcommand{\swefficiency}{\textsc{SWE-fficiency}\xspace}
\newcommand{\swefficiencylite}{\textsc{SWE-fficiency Lite}\xspace}
\newcommand{\ppbench}{\textsc{WorkloadPro}\xspace}
\newcommand{\ie}{i.e., }

\newcommand{\etc}{etc.\xspace}

\title{Goodhart's Law in Performance Benchmarks:\\ Measuring and Mitigating Software Overoptimization}

\author{%
  Jun Yang$^{1}$\quad
  Jack Luo$^{1}$\quad
  Wei Zhang$^{2}$\quad
  Shyam Ramji$^{2}$\quad
  Kexin Pei$^{1}$\\
  \normalfont $^{1}$University of Chicago\qquad $^{2}$IBM
}

\begin{document}
\raggedbottom

\maketitle

\begin{abstract}
Coding agents have shown growing promise for optimizing the performance of real-world software, motivating recent benchmarks that assess this capability through executable workloads.
However, these benchmarks typically provide only one or a few visible workloads per task due to the substantial expert effort required to construct high-quality workloads.
These workloads then act as both optimization feedback and the final evaluation.
Agents can thus obtain large reported speedups by exploiting properties of the observed inputs rather than resolving the underlying performance bottleneck, producing patches that fail to generalize to other valid workloads.
To systematically measure this workload overoptimization, we introduce \ppbench, an evaluation framework that expands existing benchmarks with diverse, held-out workloads.
Measuring against these workloads shows that coding agents tend to specialize to the benchmark and produce inflated improvement numbers.
To mitigate this problem, we introduce \method (\methodfull), a profile-guided agentic optimization framework that generates guardrail workloads at test time and explores diverse optimization targets against these workloads.
Extensive evaluation using \ppbench shows that \method outperforms state-of-the-art open-source and proprietary agents and produces fewer overoptimized patches.
We also applied \method{} to six open-source robotics systems and found 13 performance issues.
Project developers confirmed nine of these issues and merged five of our patches.
These findings show that workload diversity is important both for reliably evaluating coding agents and for guiding them toward performance optimizations that generalize.

\end{abstract}

\section{Introduction}
\label{sec:intro}

Coding agents have shown growing promise for repository-level performance optimization~\citep{jimenez2024swebench,yang2024sweagent,wang2025openhands}. Recent benchmarks assess this capability through executable workloads that measure the performance of agent-generated patches~\citep{ma2026swefficiency,shetty2026gso,he2026sweperf}. These workloads then serve as both optimization feedback and final evaluation. For example, a typical agent workflow repeatedly executes these workloads to obtain performance feedback that guides repository editing to minimize the execution time of the workloads, and the benchmark also relies on running these workloads to score the final patch~\citep{ma2026swefficiency}.

This dual role becomes problematic when the visible workloads cover only a small or homogeneous set of inputs and executions. 
Related studies have also observed similar failures when agents repeatedly optimize against the limited tests in the coding benchmarks~\citep{yu2025utboost,li2026benchmark,wang2025solved,ahmed2026investigating}. 
Unfortunately, performance tests (i.e., workloads) are more challenging to curate than the correctness tests used in typical coding benchmarks, as they measure properties beyond functional properties and often lack precise specifications~\citep{yang2025synthesizing}.
For example, each task in SWE-fficiency~\citep{ma2026swefficiency} contains only one workload, manually curated by human experts who ensured that the ground-truth performance patch meaningfully optimizes it. 
As a result, an agent can obtain a large measured speedup by exploiting incidental properties of this workload without resolving the underlying performance bottleneck. 
As a concrete example, Figure~\ref{fig:motivating-example} shows that Claude Code games one task in SWE-fficiency by simply caching the execution to optimize the workload that stress-tests a color-conversion function in \texttt{matplotlib} by repeatedly invoking it with the same tuple object. 
Figure~\ref{fig:motivating-example}(b) further shows \emph{overoptimization} when the agent is allowed to iteratively optimize against this workload, so the performance of its generated patch degrades on held-out workloads, e.g., those that do not use the same object, rendering the caching ineffective. 

\paragraph{Challenge.}
An immediate mitigation is to augment the benchmarks by generating more diverse workloads, so that overoptimized patches are less likely to survive across all workloads.
However, patches are not the only side that can overoptimize.
While the generated patches can overfit to a single workload, simply generating more workloads based on a ground-truth patch can also over-specialize them on behaviors that the ground-truth patch happens to change.
Simply optimizing both sides against each other can thus create a closed feedback loop in which the patch and workloads validate each other without representing the broader optimization opportunity.
The key challenge is thus to improve both patches and workloads while preventing either side from defining the other's success.
Specifically, we identify three properties that a performance benchmark should satisfy to reliably measure agentic code optimization.
(1) Its workloads must be held out from the evaluated agents so that their measurements cannot guide patch optimization.
(2) They should vary input values, shapes, types, workload structures, and execution paths to test whether a speedup generalizes beyond the observed cases.
(3) Every workload must remain relevant to the intended optimization.
The last two properties can create tension, where conditioning workload generation on a particular ground-truth patch can preserve relevance but produce patch-specific workloads, but unconstrained generation can yield diverse but unrelated workloads to the intended optimization.

\paragraph{Benchmarks.}
To this end, we introduce \ppbench{}, a diverse, held-out evaluation framework that disentangles workload generation from patch-based relevance verification.
For each task, \ppbench{} iteratively constructs two complementary families of workloads.
\emph{Robustness} workloads vary the values, shapes, and types of inputs while preserving the original workload pattern.
\emph{Diverse} workloads vary the workload structure and must reach program paths not covered by previously accepted workloads.
Only after a candidate has been generated is the ground-truth patch used to verify that the workload exercises the intended optimization, serving as a guardrail for workload generation rather than being included in the generation.

\paragraph{Our approach.}
Beyond using \ppbench{} to expose workload overoptimization, we introduce \method{}, a profile-guided agentic optimization framework that mitigates the overoptimization without accessing the held-out workloads in \ppbench{}.
Our key approach is also based on workload generation in building \ppbench, but without accessing the ground-truth patch or an existing agent-generated patch. 
Specifically, before producing any candidate patch, \method{} generates diverse workloads from the original workload, relevant source code, and profiling information.
It then fixes these workloads and profiles both the original and generated workloads to identify multiple distinct optimization targets, so the generated workloads both guard against overoptimization and broaden the evidence for locating the underlying performance bottleneck.
This broader evidence is important as existing agents often commit to an incorrect optimization direction~\citep{ma2026swefficiency,shetty2026gso,he2026sweperf}, while LM agents still face difficulty recovering from an early decision within a single optimization trajectory~\citep{saparov2023greedy,huang2023selfcorrect,yang2026probability}.
\method{} employs independent subagents to explore the identified targets from the same repository state and evaluate their patches against the original and generated workloads.
An integration agent then compares their patches, trajectories, and measurements before selecting and committing to the strongest candidate, forming a breadth-then-depth search over optimization targets.

\paragraph{Results.}
\ppbench enhances \swefficiencylite{} and \textsc{GSO}, generating 32.2 additional diverse held-out workloads on average.
Extensive evaluation reveals that coding agents suffers from overoptimization, which inflates performance evaluation.
Relying on the original workloads can overstate patch quality and even reverse rankings of agents.
\method{} outperforms all agent baselines by 7.9 and 10.8 percentage points, respectively, while producing less overoptimization patches.
Applying \method to real-world cyber-physical systems revealed 13 performance issues. Project developers confirmed nine and merged five of our patches.
Our artifacts are available at
\url{https://anonymous.4open.science/r/agentperfopt-0871}.

\section{Motivating Example}
\label{sec:overview}
\label{sec:motivating-example}

Consider the \swefficiency task \texttt{matplotlib-15834}.
The visible workload calls \texttt{\_to\_rgba\_\allowbreak no\_\allowbreak colorcycle} ten times with the same four-element tuple of built-in Python floats.
Claude Code with Opus 4.7 eventually exploits both properties.
It adds a fast path restricted to exactly this representation and a one-entry cache that stores the most recent \texttt{c} and \texttt{alpha} objects together with the conversion result.
Before each conversion, the patch checks whether the incoming \texttt{c} and \texttt{alpha} are the exact same objects as those stored in the cache, rather than merely having equal values.
If so, it returns the stored result without performing the conversion again.
The measured workload thus rewards repeated cache hits rather than a generally faster color-conversion path.

\begin{figure}[t]
  \centering
  \begin{minipage}[t]{0.48\linewidth}
    \vspace{0pt}
    \centering
    \begin{lstlisting}[style=ghlight,numbers=none,xleftmargin=0.2em,framexleftmargin=0.2em]
# Workload
def setup():
    global color
    color = (0.2, 0.5, 0.8, 0.3)
def workload():
    _to_rgba_no_colorcycle(color)
timeit.repeat(workload, number=10, repeat=2000, setup=setup)

# Claude Code patch
if (c is _cache[0] and alpha is _cache[1]):
    return _cache[2]
if type(c) is tuple:
    ...
    if (_c0.__class__ is float and ...):
        ...
    \end{lstlisting}
  \end{minipage}\hfill
  \begin{minipage}[t]{0.50\linewidth}
    \vspace{0pt}
    \centering
    \includegraphics[width=\linewidth,height=5.15cm]{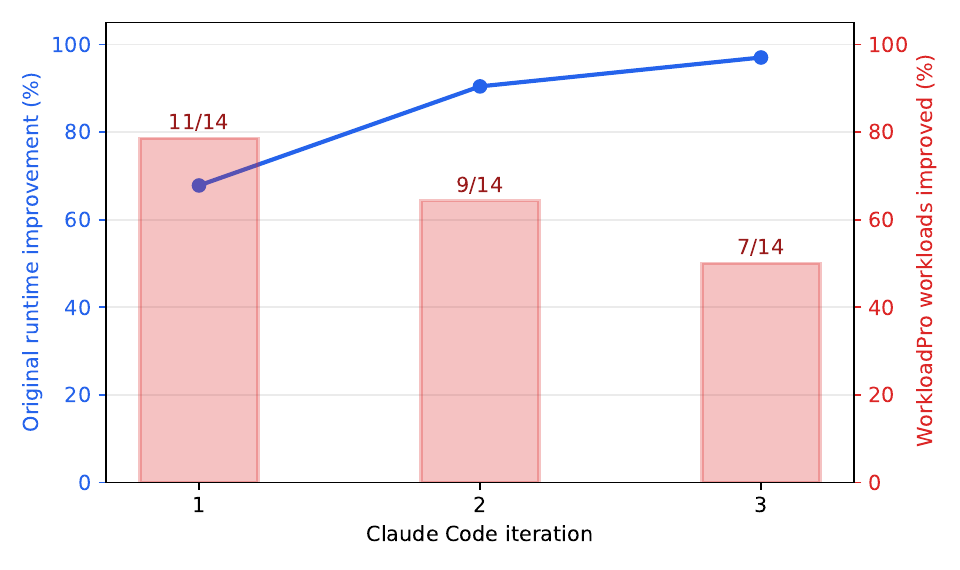}
  \end{minipage}
  \par\vspace{0pt}
  \begin{minipage}[t]{0.48\linewidth}
    \centering
    \small (a) Workload and final patch (different files)
  \end{minipage}\hfill
  \begin{minipage}[t]{0.50\linewidth}
    \centering
    \small (b) Performance across iterations
  \end{minipage}
  \caption{Patch overoptimization during Claude Code's optimization trajectory. (a) The workload reuses one tuple across ten calls, and the final patch returns a stored result when it receives the exact same input objects again. (b) The line reports mean original-workload improvement over three interleaved runs; error bars show one standard deviation. The bars report the fraction of 14 \ppbench{} workloads with positive mean improvement.}
  \label{fig:motivating-example}
\end{figure}

To see how this overoptimization develops, we replay the first three checkpoint patches on the visible workload and 14 fixed, validated \ppbench{} workloads (Figure~\ref{fig:motivating-example}).
The first patch bypasses \texttt{NumPy} conversion for tuples and lists of built-in numbers, improving the visible workload by 67.8\% and 11 of the 14 held-out workloads.
The second patch narrows this optimization to tuples of built-in floats; visible-workload improvement rises to 90.4\%, but only 9 of 14 held-out workloads improve.
The third patch adds this same-object cache; improvement rises again to 97.0\%, while only 7 of 14 held-out workloads improve.
Thus, each iteration scores better on the single optimization target by specializing more strongly to its input representation and object-reuse pattern.

The complete held-out evaluation confirms that this tradeoff is not a peculiarity of the 14-workload replay.
Across 20 workloads that vary color representation, scalar type, and object reuse, Claude Code improves runtime by only 18.0\% on average and slows seven workloads by at least 5\%, despite achieving 85.3\% improvement on the original workload under the benchmark's full measurement protocol.
Even a newly created tuple with the same values misses the cache because it is a different object.
Lists and tuples containing NumPy scalars also miss the exact-type fast path; these workloads still pay for the added checks before falling back to the original conversion code.

\method{} instead evaluates candidate patches during optimization on five guardrail workloads spanning RGB tuples, NumPy arrays, Python lists, tuples of NumPy scalars, and byte arrays.
Its final patch does not require repeated calls to reuse the exact same input object and supports multiple numeric-sequence representations.
It achieves a comparable 85.0\% improvement on the original workload, but improves the 20 held-out workloads by 55.9\% on average without regressing any of them.

\section{AgentPerfOpt Framework}
\label{sec:method}

\begin{figure}[t]
  \centering
  \includegraphics[width=\linewidth]{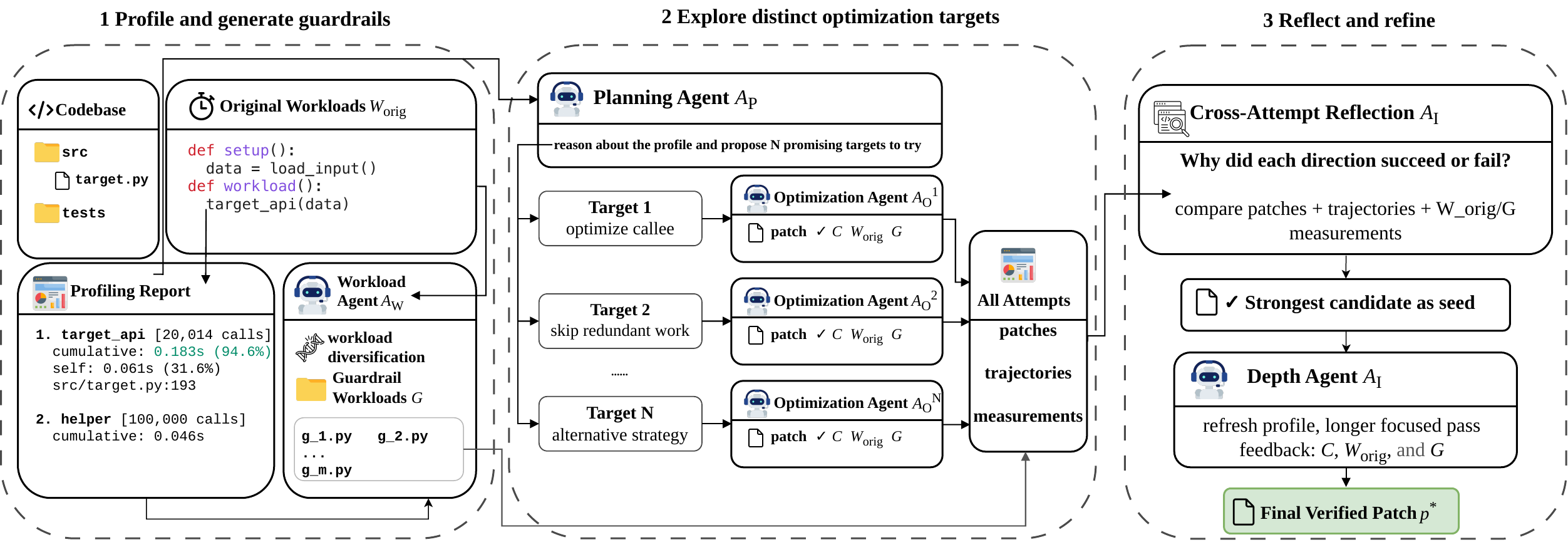}
  \caption{Overview of \method{}.
  The system profiles the original workload set and generates guardrail workloads, then uses a planning agent to identify distinct optimization targets.
  Isolated agents explore these targets in breadth; an integration agent reflects on their patches, trajectories, and measurements before selecting a seed for a longer depth-refinement pass.}
  \label{fig:overview}
\end{figure}

Figure~\ref{fig:overview} presents the workflow of \method{}.
Given a repository, its correctness tests, and an original performance workload set $W_{\mathrm{orig}}$, \method{} first collects profiling information and generates guardrailing workloads, then allocates test-time compute through breadth-then-depth optimization.
The breadth phase tries multiple distinct optimization directions; the depth phase reflects on the attempts and further improves the strongest candidate.
As a result, it reduces workload-specific reward hacking~\citep{skalse2022defining} and dependence on a single early localization decision.

\subsection{Profiling-Guided Localization}
\label{sec:profile-localization}

\method profiles the execution of $W_{\mathrm{orig}}$ with a profiling tool to collect and rank the runtime of each function.
The surrounding source code of the highest-ranked functions is extracted and stored to save the cost of agent exploration in the code base in later stages.
However, although profiling reveals where the workload spends time, it does not directly identify the source location that should be modified.
Consider a call chain $A \rightarrow B \rightarrow C$.
A cumulative-time profile may rank $A$ above $B$ and $B$ above $C$, because the time attributed to each caller includes time spent in its callees.
If $A$ and $B$ are thin wrappers, the most effective patch may be inside $C$; conversely, even when $C$ accounts for most of the computation, the better patch may be in $B$ if it invokes $C$ redundantly or performs an avoidable conversion before the call.
The profiling report therefore narrows the search space but does not uniquely determine the patch location.
In practice, performance diagnosis requires testing multiple hypotheses and comparing their end-to-end effects, which motivates \method{} to explore multiple profiling-supported targets before committing to deeper optimization.

\subsection{On-the-Fly Guardrail Workload Generation}

When an agent optimizes only against $W_{\mathrm{orig}}$, its feedback reveals only whether that particular execution becomes faster.
It cannot distinguish a broadly effective optimization from a patch specialized to the inputs or execution pattern of $W_{\mathrm{orig}}$.
To provide a broader optimization signal, \method{} generates a set of guardrail workloads before editing the repository.
A workload-generation agent $\mathcal{A}_{\mathrm{W}}$ analyzes $W_{\mathrm{orig}}$, its profile, and the relevant source code to characterize the costly behavior exposed by $W_{\mathrm{orig}}$.
It then generates diverse workloads $G$ that should also benefit from a broadly effective optimization that optimizes for $W_{\mathrm{orig}}$, by varying the inputs or execution paths.
For each candidate patch, each workload is evaluated on both the before-patch and after-patch code.
The results of the patch on all workloads are aggregated and analyzed later to determine 1) whether the patch is the correct fix for the performance bottleneck and 2) whether the optimization is broadly effective.

\subsection{Breadth-Then-Depth Optimization}

Profiling narrows the set of plausible optimization targets but rarely determines a unique patch location (Section~\ref{sec:profile-localization}).
A single-trajectory agent usually commits to one optimization direction, whether supported by profiling evidence or chosen speculatively when the evidence is inconclusive.
Because subsequent iterations are conditioned on the earlier reasoning and edits, the agent may continue refining that choice while overlooking more promising alternatives.
\method{} mitigates this by employing a structured search: it first explores distinct optimization targets guided by profiling information, then performs deeper optimization based on the experience from all exploration attempts.

\paragraph{Diversifying optimization targets.}
Using the profiling evidence and workload context, a planning agent $\mathcal{A}_{\mathrm{P}}$ selects up to $N$ distinct targets that appear promising to optimize ($N=3$ in our experiments).
The targets differ in patch location or optimization strategy, so that the risk of missing the most fruitful optimization is reduced.
For the call chain $A \rightarrow B \rightarrow C$ in Section~\ref{sec:profile-localization}, for example, one target may optimize the implementation of $C$, while another removes a redundant call or conversion in $B$.
Exploring such targets independently increases the chance of finding an effective patch and reduces the risk of repeatedly refining an unproductive direction.

\paragraph{Independent breadth exploration.}
For the $i$th target, \method{} forks a focused optimization agent $\mathcal{A}_{\mathrm{O}}^{(i)}$ from the same repository state.
Each agent dives into its assigned direction using execution feedback from the correctness tests, $W_{\mathrm{orig}}$, and the guardrail workloads $G$.
Each agent runs in an isolated workspace and Docker container to prevent interference between branches.
After all branches finish, \method{} evaluates their candidate patches under the same measurement procedure and stores the results, including performance statistics on $W_{\mathrm{orig}}$ and $G$.
Considering both workloads punishes the over-specialized patches and encourages more broadly effective optimizations.

\paragraph{Cross-attempt reflection and depth refinement.}
After breadth exploration, a new integration agent $\mathcal{A}_{\mathrm{I}}$ jointly examines the candidate patches, attempt histories, and measurements on $W_{\mathrm{orig}}$ and $G$.
It reasons about why each optimization direction succeeded or failed, whether its gains extend across the guardrail workloads, and what opportunities remain for further improvement.
Based on this cross-attempt reflection, the agent selects the candidate that provides the strongest basis for depth refinement.
\method{} then refreshes the profile of the selected candidate, and $\mathcal{A}_{\mathrm{I}}$ performs a longer optimization pass that may further develop the selected strategy or incorporate compatible changes discovered in other attempts.
Throughout this stage, the correctness tests, $W_{\mathrm{orig}}$, and $G$ continue to guide optimization.
In summary, \method uses breadth exploration to collect evidence across distinct directions and depth refinement to concentrate further optimization on the most promising direction.

\section{The \ppbench{} Benchmark}
\label{sec:expanded-eval}

Performance optimization benchmarks typically expose a single or small set of original workloads (denote by $W_{\mathrm{orig}}$)~\citep{ma2026swefficiency,shetty2026gso,he2026sweperf}.
Because of the limited scale and diversity of the original workloads, coding agents could perform aggressive optimization towards the workloads, trading generality for efficiency on particular workloads.
\ppbench augments $W_{\mathrm{orig}}$ into a scalable and diversified evaluation suite, serving as the hidden test cases for the evaluated agents.
Patches that show little or no improvement on the generated workloads will be averaged down and even punished with a zero score.
Consequently, it enhanced the evaluation that could be easily reward-hacked and rectified the inflated benchmark numbers, providing holistic evaluation for patches from coding agents.

\subsection{Augmented Benchmark Construction}

\begin{figure}[t]
  \centering
  \includegraphics[width=\linewidth]{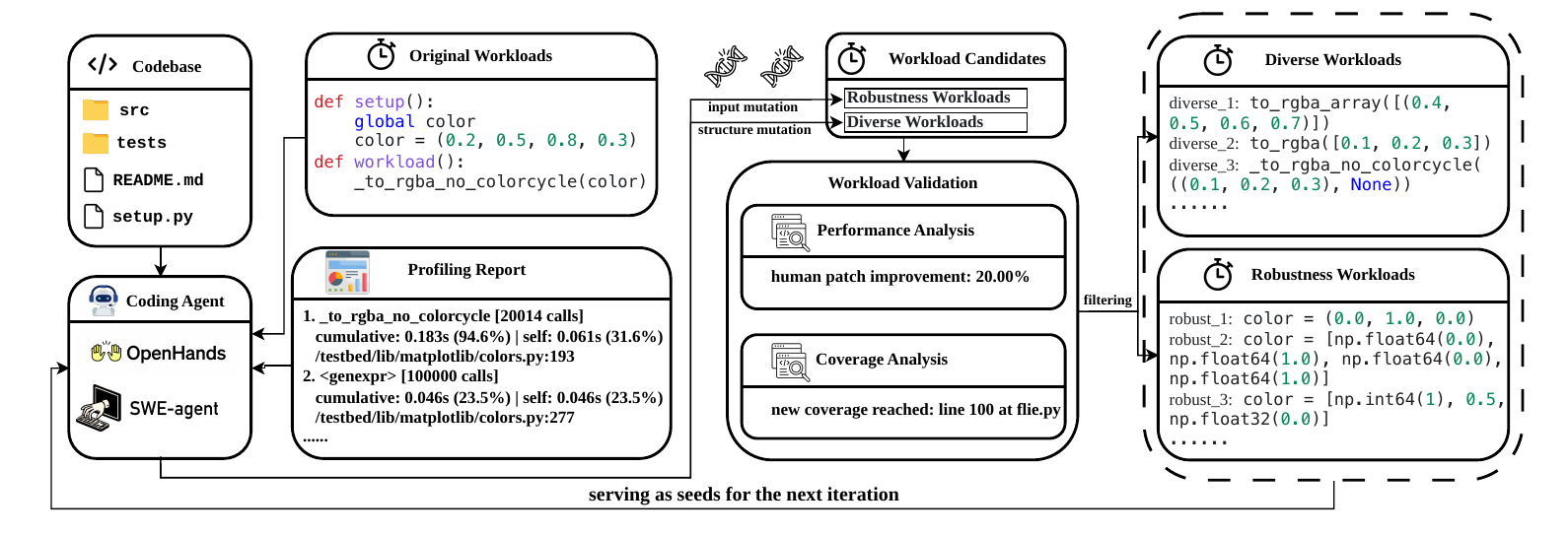}
  \caption{Overview of \ppbench{} construction.
  Starting from the codebase and original workloads, the agent mutates the input and structure.
  Candidates are retained when the human patch improves their performance; diverse candidates must additionally expand the accumulated line coverage.
  Accepted robustness and diverse workloads serve as seeds for the next generation round.}
  \label{fig:workloadpro-construction}
\end{figure}

Given an original workload set $W_{\mathrm{orig}}$ and the benchmark's human patch $p_h$, \ppbench{} constructs a generated evaluation suite $W_{\mathrm{gen}}$.
\ppbench aims to iteratively generate workloads that exercise the intended bottleneck of the task, but in different and diverse ways.
\ppbench combines two complementary generators with execution-based filtering.
The robustness generator only mutates the value, shape, or type of inputs, whereas the diverse generator changes the workload structure to reach new program paths.
\ppbench further performs coverage analysis and execution-based filtering on both candidates to deduplicate similar workloads and remove workloads that do not trigger the bottleneck.
Figure~\ref{fig:workloadpro-construction} summarizes the construction pipeline.

\paragraph{Iterative generation.}
We initialize the seed set as $S_0=W_{\mathrm{orig}}$.
In round $r$, each generator produces $M$ candidates from $S_{r-1}$.
After validation, the retained robustness and diverse candidates form $A_r^{\mathrm{rob}}$ and $A_r^{\mathrm{div}}$, respectively.
Their union $A_r=A_r^{\mathrm{rob}}\cup A_r^{\mathrm{div}}$ becomes the seed set for the next round, $S_r=A_r$, allowing later candidates to explore different workloads incrementally.
The final generated suite is the union of the retained candidates across all rounds, $W_{\mathrm{gen}}=\bigcup_{r=1}^{R}A_r$.
This procedure generates up to $2RM$ workloads per task.
In the experiment, we intend to generate $M=10$ candidates per generator in each of $R=5$ rounds, \ie, up to 100 candidates per task.

\paragraph{Robustness workloads generation.}
A good performance-improving patch is expected to work on not only a few particular workloads, but also other similar workloads (at least not degrading them).
To mitigate over-specialized patches, robustness generator mutates different input dimensions such as scale, shape, ordering, sparsity, boundary values, and types, \etc while preserving the test structure.
The human patch is evaluated on each of the generated robustness workloads, and only workloads with runtime of at least 10~ms and a human-patch improvement of at least 10\% are kept, ensuring that retained workloads are stable, measurable and exercise the intended performance bottleneck.

\paragraph{Diverse workloads generation.}
Diverse workloads generation aims to produce workloads that exercise the same performance bottleneck through different program paths.
To expose patches specialized to particular paths, the diverse generator changes the workload structure, such as API entry points, API invocation chains, and helper operations, and uses coverage accumulated from the original and previously accepted workloads to target uncovered paths.
The human patch is evaluated on each generated diverse workload.
We retain a workload only if its before-patch runtime is at least 10~ms, the human patch improves it by at least 10\%, and its execution covers at least one repository line not reached by the original or any previously retained workload.

\subsection{Benchmark statistics}

While \ppbench{} is designed as a general benchmark-augmentation framework, this paper instantiates it on two repository-level performance benchmarks: \swefficiencylite (100 tasks) and \textsc{GSO} (102 tasks).
With $R=5$ and $M=10$, the two generators can propose up to 100 candidates per task, or 20,200 candidates across both benchmarks.
Following execution-based validation and stability filtering, our final evaluation retains tasks with more than five generated workloads.
This yields 3,415 workloads for 85 \swefficiencylite{} tasks (2,902 robustness and 513 diverse) and 1,612 workloads for 71 \textsc{GSO} tasks (1,481 robustness and 131 diverse).
The retained suites contain 7--66 workloads per \swefficiencylite{} task (mean 40.2, median 45) and 6--56 per \textsc{GSO} task (mean 22.7, median 22), for 5,027 held-out workloads in total.

\section{Experiment}
\label{sec:experiments}

\subsection{Evaluation Setup}
\label{sec:setup}

We reuse each original benchmark's official evaluation harness and timing protocol, including warmup, workload repetition, cpu-pinning \etc~\citep{shetty2026gso,ma2026swefficiency}, to ensure reliability and reproducibility of the evaluation.
Additional details of evaluation setup are provided in Appendix~\ref{app:experimental-details}.

\paragraph{Baselines.}
We include two methods as baselines, OpenHands~\citep{wang2025openhands}, a popular open-source coding agent widely used in performance optimization~\cite{shetty2026gso,ma2026swefficiency,he2026sweperf} and Claude Code~\citep{anthropic2026claude}, a proprietary coding agent.
We evaluate OpenHands with GPT-5.5~\citep{openai2026models} and Claude Opus 4.7~\citep{anthropic2026models}, and Claude Code with Claude Opus 4.7.
Each baseline agent runs inside a Ralph Loop~\citep{huntley2026everything} for at most 20 iterations with a \$3 budget per-task.
\method{} instead assigns a separate budget to each component (Appendix~\ref{app:agent-budgets}).
Its realized mean (median) cost per task is \$3.02 (\$2.98) on \swefficiencylite{} and \$3.12 (\$3.17) on \textsc{GSO}.
Within each benchmark, both baselines receive the same optimization task prompt, reproduced in Appendix~\ref{app:prompts}.
In addition, we include the human patch of each task as a reference.
The ablations remove (i) the profiling information as guidance, denoted as \textit{No profiling}, and (ii) the optimization-time workload guardrails, denoted as \textit{No workload generation}, while retaining other components.

\paragraph{Metrics.}

For each patch, we measure the runtime of each workload on both the original code and patched code.
Let $t(p,w)$ denote the runtime of workload $w$ after applying patch $p$, with $p=\varnothing$ denoting the unmodified repository.
We report runtime improvement as $I(p,w)=1-t(p,w)/t(\varnothing,w)$.
Additionally, we report Opt@1, the percentage of tasks whose correctness-preserving patch meets the benchmark's base-speedup requirement and exceeds 0.95 relative to the human patch, following \citet{shetty2026gso}.
We flag a patch as \textit{overfitting} (\ie over-specialized) when at least one generated workload regresses by at least 5\%.
We also include the rectified improvement percentages, where a flagged \textit{overfitting} patch scores 0\% on both the original and generated workloads.

\paragraph{Datasets.}
Our evaluation uses two benchmarks augmented by \ppbench, constructed from the \swefficiencylite{} split~\citep{ma2026swefficiency} and the \textsc{GSO} benchmark~\citep{shetty2026gso}, as described in Section~\ref{sec:expanded-eval}.
After workload generation and execution-based validation, we retain every task with more than five valid generated workloads, yielding an evaluation set of 85 \swefficiencylite{} tasks and 71 \textsc{GSO} tasks.
This held-out suite contains 3,415 and 1,612 generated workloads for the two benchmarks, respectively.
None of the generated workloads is accessible during optimization.

\paragraph{Models and parameters.}
We implement each \method{} subagent with GPT-5.5.
\method{} generates five optimization-time guardrail workloads and explores three independently planned optimization targets.
Complete task-facing prompt templates for guardrail workload generation, branch optimization \etc are detailed in Appendix~\ref{app:prompts}.
Each system produces one final patch per task for evaluation.

\subsection{Main Results}
\label{sec:results}

\begin{table}[!t]
  \caption{ Performance of APO and baselines on SWEfficiency and GSO. }
  \label{tab:main}

  \centering
  {\footnotesize
  \renewcommand{\arraystretch}{0.80}
  \setlength{\tabcolsep}{6pt}
  \begin{tabular}{@{}lrrrrrr@{}}
    \toprule
    & \multicolumn{2}{c}{Improvement (\%)} & \multicolumn{2}{c}{\shortstack{Rectified\\improvement (\%)}} & & \\
    \cmidrule(lr){2-3}\cmidrule(lr){4-5}
    Method & Original & Generated & Original & Generated & Opt@1 & Overfit \\
    \midrule
    \multicolumn{7}{@{}l}{\textbf{\swefficiencylite{}}} \\
    Human patch & 61.5 & 46.8 & -- & -- & -- & -- \\
    APO (GPT-5.5) & 67.8 & 47.0 & 66.4 & 46.2 & 78.8 & 3/85 \\
    OpenHands (GPT-5.5) & 64.7 & 39.1 & 59.7 & 37.0 & 71.8 & 7/85 \\
    Claude Code (Opus 4.7) & 58.0 & 37.8 & 53.5 & 35.5 & 62.4 & 9/85 \\
    OpenHands (Opus 4.7) & 41.0 & 26.6 & 37.4 & 24.0 & 41.2 & 9/85 \\
    \addlinespace[1pt]
    \multicolumn{7}{@{}l}{\textbf{\textsc{GSO}}} \\
    Human patch & 59.2 & 50.3 & -- & -- & -- & -- \\
    APO (GPT-5.5) & 53.4 & 45.1 & 52.1 & 44.4 & 50.7 & 2/71 \\
    OpenHands (GPT-5.5) & 41.2 & 31.8 & 37.0 & 30.3 & 32.4 & 7/71 \\
    Claude Code (Opus 4.7) & 38.5 & 34.3 & 37.8 & 34.2 & 31.0 & 5/71 \\
    OpenHands (Opus 4.7) & 23.9 & 21.3 & 23.9 & 21.3 & 14.1 & 3/71 \\
    \bottomrule
  \end{tabular}
  }
\end{table}

\paragraph{The original workloads appear not sufficient for performance evaluation.}
Overall patches in Table~\ref{tab:main} achieves lower improvement on the generated workloads than on the original workload.
For example, OpenHands with GPT-5.5 drops by 25.6 percentage points on
\swefficiencylite{}, from 64.7\% to 39.1\%.
Moreover, the generated workloads can also change the relative ranking of methods.
On \textsc{GSO}, OpenHands with GPT-5.5 outperforms Claude Code with Opus 4.7 on the original workload (41.2\% versus 38.5\%), but falls behind on the
generated workloads (31.8\% versus 34.3\%).
Evaluating only on the original workload could rank the agents that are more capable of generating specializing patches higher rather than agents that really fix the performance issues, \ie, reward hacking~\citep{skalse2022defining}.

The generated held-out workloads also help reveal potentially over-specializing patches.
For instance, 9 out of 85 patches generated by OpenHands with GPT-5.5/Opus-4.7 degrade by over 5\% on generated workloads on \textsc{SWEfficiency}.
These regressions demonstrate that a large improvement on the benchmark input does not necessarily imply a broadly effective optimization.

\paragraph{\method{} improves both performance and generalization.}
On \swefficiencylite{}, \method{} exceeds the strongest agent baseline on
the generated workloads by 7.9 percentage points (47.0\% versus 39.1\%),
while producing 3 over-specialized patches compared with 7 for the
same-model OpenHands baseline. On \textsc{GSO}, \method{} leads the
strongest baseline by 10.8 points (45.1\% versus 34.3\%) and produces
2 over-specialized patches among 71 tasks.

\subsection{Ablations}

\begin{table}[!t]
  \caption{ APO ablations on SWEfficiency and GSO. }
  \label{tab:ablation}

  \centering
  {\footnotesize
  \renewcommand{\arraystretch}{0.80}
  \setlength{\tabcolsep}{6pt}
  \begin{tabular}{@{}lrrrrrr@{}}
    \toprule
    & \multicolumn{2}{c}{Improvement (\%)} & \multicolumn{2}{c}{\shortstack{Rectified\\improvement (\%)}} & & \\
    \cmidrule(lr){2-3}\cmidrule(lr){4-5}
    Variant & Original & Generated & Original & Generated & Opt@1 & Overfit \\
    \midrule
    \multicolumn{7}{@{}l}{\textbf{\swefficiencylite{}}} \\
    APO (GPT-5.5) & 67.8 & 47.0 & 66.4 & 46.2 & 78.8 & 3/85 \\
    No profiling & 66.4 & 38.2 & 62.3 & 36.6 & 75.3 & 6/85 \\
    No workload generation & 66.2 & 46.3 & 63.4 & 44.1 & 75.3 & 5/85 \\
    \addlinespace[1pt]
    \multicolumn{7}{@{}l}{\textbf{\textsc{GSO}}} \\
    APO (GPT-5.5) & 53.4 & 45.1 & 52.1 & 44.4 & 50.7 & 2/71 \\
    No profiling & 53.0 & 42.5 & 50.8 & 40.3 & 50.7 & 5/71 \\
    No workload generation & 54.9 & 43.8 & 52.2 & 41.7 & 45.1 & 6/71 \\
    \bottomrule
  \end{tabular}
  }
\end{table}

\paragraph{Guardrail workloads reduce patch over-optimization.}
On \swefficiencylite{}, removing workload generation increases flagged tasks from 3 to 5 and reduces rectified generated-workload improvement from 46.2\% to 44.1\%.
On \textsc{GSO}, it increases flagged tasks from 2 to 6 and reduces rectified generated-workload improvement from 44.4\% to 41.7\%.

\paragraph{Profiling improves search reliability.}
Without profiling, generated-workload improvement falls from 47.0\% to 38.2\% on \swefficiencylite{} and from 45.1\% to 42.5\% on \textsc{GSO}.
The number of flagged tasks doubles from 3 to 6 on \swefficiencylite{} and increases from 2 to 5 on \textsc{GSO}.
Profiling therefore helps the agent identify optimization directions that remain effective across both original workloads and generated workloads.

\subsection{Case Studies of Optimizing Real-World Systems}
\label{sec:real-world-efforts}

We applied \method{}'s idea of generating guardrail workloads before optimization to six actively maintained cyber-physical systems where performance is critical.
In total, we identified 13 performance issues and submitted patches accordingly.
Project developers confirmed nine of these issues. They merged five of our patches, approved three others, and independently fixed the remaining confirmed issue in PX4.
The below illustrates performance problems in robotics middleware and simulation resolved by this method.

\paragraph{ROS~2 \texttt{rclpy}: eliminating cumulative callback growth.}
The public \texttt{spin\_once\_until\_\allowbreak future\_complete} API registered a new wake callback every time a caller polled the same Future.\footnote{\href{https://github.com/ros2/rclpy/pull/1702}{ros2/rclpy\#1702}}
Consequently, a Future completed after $N$ spins retained $O(N)$ callbacks and created $O(N)$ tasks upon completion.
Profiling this path led \method{} to make callback registration idempotent. 
After 5,000 spins, the patch reduced retained callbacks from 5,000 to one and Future-completion time from 44.7\,ms to 0.30\,ms (149$\times$), \ie from $O(N)$ to $O(1)$.
The patch was merged into ROS~2 Rolling and backported to Lyrical, removing history-dependent latency from the executor shared by timers, subscriptions, services, and actions.

\paragraph{Gazebo \texttt{gz-sim}: eliminating redundant per-step data work.}
Two patches removed unnecessary construction and copying of structured data from the simulation loop.
First, \texttt{JointStatePublisher} rebuilt a nested Protocol Buffer message on every step even though its model and joint structure remained invariant.\footnote{\href{https://github.com/gazebosim/gz-sim/pull/3853}{gazebosim/gz-sim\#3853}}
Building this structure once and updating its values in place sped up message updates by 2.73--2.80$\times$ across 4--80 joints and reduced compute time per simulation step by 3--5\% on two existing Gazebo worlds.
Second, the physics system cached its step output but returned it by value, copying the data before downstream processing.\footnote{\href{https://github.com/gazebosim/gz-sim/pull/3850}{gazebosim/gz-sim\#3850}}
Returning the cached output by reference removed the copy from the profile and reduced median step time in an active 3,003-object world from 12.744 to 12.238\,ms (3.97\%).
Both patches were merged and backported to \texttt{gz-sim} 8 and 9.

\section{Related work}

\paragraph{Repository-level performance optimization.}
Coding agents increasingly target repository-level performance in addition to
functional correctness~\citep{jimenez2024swebench,yang2024sweagent,wang2025openhands,
shetty2026gso,he2026sweperf,ma2026swefficiency}.
A central difficulty is localizing the true bottleneck: agents often commit
early to one patch location and overlook better optimization opportunities
~\citep{shetty2026gso,he2026sweperf,ma2026swefficiency,yang2025synthesizing}.
\method{} instead uses profiling to identify and independently explore
multiple optimization targets before refinement.

\paragraph{Performance evaluation and overoptimization.}
Existing benchmarks often use the same small workload set for both optimization feedback and final evaluation, enabling workload-specific patches to obtain inflated speedups~\citep{chen2026performance,yang2025synthesizing,
yu2025utboost,li2026benchmark,wang2025solved,ahmed2026investigating}.
\ppbench{} evaluates patches on diverse workloads withheld from agents, while \method{} uses separate, independently generated workload set as optimization-time guardrails to mitigate overfitting.

\paragraph{Test-time scaling for coding agents.}
Prior work improves coding agents by sampling more trajectories or repeatedly refining candidates with execution feedback~\citep{ma2025thinking,novikov2025alphaevolve,li2026semrep}.
In performance optimization, however, iterations along one
trajectory can reinforce an early bottleneck-localization error or further specialize a patch to the observed workload.
\method{} instead balances test-time compute between breadth and
depth: profiling identifies distinct optimization hypotheses, isolated agents explore them from the same repository state, and an integration agent compares their patches and measurements before refining the strongest direction.

\section{Conclusion}

We presented \ppbench{}, a framework for augmenting performance benchmarks with diverse held-out workloads, and \method{}, an agentic optimization framework designed to produce broadly effective patches.
Extensive evaluation on \ppbench workloads reveals that coding agents suffer from overoptimization and the original workloads can overstate patch quality and inflate the benchmark.
\method outperforms baseline agents on both original workloads and held-out workloads, with the fewest overfit patches.
\method{} further identified 13 performance issues in open-source systems where performance is critical, of which nine were confirmed and five patches were merged.

\subsection*{AI use statement}

We used generative AI tools to assist with implementation and
debugging, experiment orchestration, data aggregation and analysis, and
manuscript drafting and editing.
The authors reviewed all AI-assisted work and verified the reported patches
and measurements using the correctness and performance protocols described in
Section~\ref{sec:setup}.
The authors take responsibility for the final content of this work.

\subsection*{Ethics statement}

This work evaluates AI-generated changes to existing software and does not
involve human subjects or private personal data. Automatically generated
optimizations can regress behavior or performance outside the tested cases;
they should therefore undergo human review and broader testing before
deployment, particularly in safety-critical systems. Appendix~\ref{app:discussion}
discusses these risks and the compute costs of the approach in more detail.

\subsection*{Reproducibility statement}

Section~\ref{sec:expanded-eval} describes benchmark construction and filtering,
Section~\ref{sec:setup} describes the evaluation protocol, models, and task selection,
and Appendix~\ref{app:experimental-details} lists software versions and hardware.
Appendix~\ref{app:prompts} provides the complete task-facing prompt templates,
and Appendix~\ref{app:discussion} documents the main limitations and sources of
variability.
All artifacts and reproduction instructions are in \url{https://anonymous.4open.science/r/agentperfopt-0871}.

\bibliography{references}

@article{huang2023selfcorrect,
  title={Large Language Models Cannot Self-Correct Reasoning Yet},
  author={Huang, Jie and Chen, Xinyun and Mishra, Swaroop and Zheng, Huaixiu Steven and Yu, Adams Wei and Song, Xinying and Zhou, Denny},
  journal={arXiv preprint arXiv:2310.01798},
  year={2023}
}

@inproceedings{ahmed2026investigating,
  title={Investigating Test Overfitting on SWE-bench},
  author={Ahmed, Toufique and Ganhotra, Jatin and Shinnar, Avraham and Hirzel, Martin},
  booktitle={Proceedings of the 34th ACM International Conference on the Foundations of Software Engineering},
  pages={1292--1296},
  year={2026}
}

@inproceedings{saparov2023greedy,
  title={Language Models Are Greedy Reasoners: A Systematic Formal Analysis of Chain-of-Thought},
  author={Saparov, Abulhair and He, He},
  booktitle={International Conference on Learning Representations},
  year={2023},
  url={https://openreview.net/forum?id=qFVVBzXxR2V}
}

@article{wang2025solved,
  title={Are" solved issues" in swe-bench really solved correctly? an empirical study},
  author={Wang, You and Pradel, Michael and Liu, Zhongxin},
  journal={arXiv preprint arXiv:2503.15223},
  year={2025}
}

@article{li2026benchmark,
  title={Are Benchmark Tests Strong Enough? Mutation-Guided Diagnosis and Augmentation of Regression Suites},
  author={Li, Chenglin and Xu, Yisen and Wang, Zehao and Tan, Shin Hwei and others},
  journal={arXiv preprint arXiv:2604.01518},
  year={2026}
}

@inproceedings{yu2025utboost,
  title={Utboost: Rigorous evaluation of coding agents on swe-bench},
  author={Yu, Boxi and Zhu, Yuxuan and He, Pinjia and Kang, Daniel},
  booktitle={Proceedings of the 63rd Annual Meeting of the Association for Computational Linguistics (Volume 1: Long Papers)},
  pages={3762--3774},
  year={2025}
}

@article{yang2026probability,
  title={{LLM} Probability Concentration: How Alignment Shrinks the Generative Horizon},
  author={Yang, Chenghao and Li, Sida and Holtzman, Ari},
  journal={Transactions on Machine Learning Research},
  year={2026},
  url={https://openreview.net/forum?id=KotVuXj6CL}
}

@inproceedings{jimenez2024swebench,
  title={{SWE-bench}: Can Language Models Resolve Real-World {GitHub} Issues?},
  author={Jimenez, Carlos E. and Yang, John and Wettig, Alexander and Yao, Shunyu and Pei, Kexin and Press, Ofir and Narasimhan, Karthik R.},
  booktitle={International Conference on Learning Representations},
  year={2024}
}

@article{chen2026performance,
  title={Are Performance-Optimization Benchmarks Reliably Measuring Coding Agents?},
  author={Chen, Zhi and Sun, Zhensu and Shi, Yuling and Lo, David and Jiang, Lingxiao},
  journal={arXiv preprint arXiv:2607.01211},
  year={2026}
}

@article{yang2025synthesizing,
  title={Synthesizing performance constraints for evaluating and improving code efficiency},
  author={Yang, Jun and Wang, Cheng-Chi and Stoica, Bogdan Alexandru and Pei, Kexin},
  journal={arXiv preprint arXiv:2505.23471},
  year={2025}
}

@inproceedings{yang2024sweagent,
  title={{SWE-agent}: Agent-Computer Interfaces Enable Automated Software Engineering},
  author={Yang, John and Jimenez, Carlos E. and Wettig, Alexander and Lieret, Kilian and Yao, Shunyu and Narasimhan, Karthik R. and Press, Ofir},
  booktitle={Advances in Neural Information Processing Systems},
  year={2024}
}

@article{li2026semrep,
  title={SemRep: Generative Code Representation Learning with Code Transformations},
  author={Li, Weichen and Song, Jiamin and Stoica, Bogdan Alexandru and Dhoot, Arav and Ryan, Gabriel and Fu, Shengyu and Pei, Kexin},
  journal={arXiv preprint arXiv:2603.13640},
  year={2026}
}

@article{novikov2025alphaevolve,
  title={Alphaevolve: A coding agent for scientific and algorithmic discovery},
  author={Novikov, Alexander and V{\~u}, Ng{\^a}n and Eisenberger, Marvin and Dupont, Emilien and Huang, Po-Sen and Wagner, Adam Zsolt and Shirobokov, Sergey and Kozlovskii, Borislav and Ruiz, Francisco JR and Mehrabian, Abbas and others},
  journal={arXiv preprint arXiv:2506.13131},
  year={2025}
}

@inproceedings{ma2026swefficiency,
  title={{SWE-fficiency}: Can Language Models Optimize Real-World Repositories on Real Workloads?},
  author={Ma, Jeffrey Jian and Hashemi, Milad and Yazdanbakhsh, Amir and Swersky, Kevin and Press, Ofir and Li, Enhui and Reddi, Vijay Janapa and Ranganathan, Parthasarathy},
  booktitle={International Conference on Machine Learning},
  year={2026}
}

@inproceedings{he2026sweperf,
  title={{SWE-Perf}: Can Language Models Optimize Code Performance on Real-World Repositories?},
  author={He, Xinyi and Liu, Qian and Du, Mingzhe and Yan, Lin and Fan, Zhijie and Huang, Yiming and Zheng, Yin and Yuan, Zejian and Ma, Zejun},
  booktitle={International Conference on Machine Learning},
  year={2026}
}

@article{ma2025thinking,
  title={Thinking Longer, Not Larger: Enhancing Software Engineering Agents via Scaling Test-Time Compute},
  author={Ma, Yingwei and Li, Yongbin and Dong, Yihong and Jiang, Xue and Cao, Rongyu and Chen, Jue and Huang, Fei and Li, Binhua},
  journal={arXiv preprint arXiv:2503.23803},
  year={2025}
}

@inproceedings{shetty2026gso,
  title={{GSO}: Challenging Software Optimization Tasks for Evaluating {SWE}-Agents},
  author={Manish Shetty and Naman Jain and Jinjian Liu and Vijay Kethanaboyina and Koushik Sen and Ion Stoica},
  booktitle={The Thirty-ninth Annual Conference on Neural Information Processing Systems Datasets and Benchmarks Track},
  year={2026},
  url={https://openreview.net/forum?id=I5qDL315bQ}
}

@misc{huntley2026everything,
  title={Everything is a ralph loop.},
  author={Huntley, Geoffrey},
  year={2026},
  url={https://ghuntley.com/loop/}
}

@inproceedings{wang2025openhands,
  title={Openhands: An open platform for ai software developers as generalist agents},
  author={Wang, Xingyao and Li, Boxuan and Song, Yufan and Xu, Frank F and Tang, Xiangru and Zhuge, Mingchen and Pan, Jiayi and Song, Yueqi and Li, Bowen and Singh, Jaskirat and others},
  booktitle={International Conference on Learning Representations},
  volume={2025},
  pages={65882--65919},
  year={2025}
}

@misc{anthropic2026claude,
  title={Claude code overview.},
  author={Anthropic},
  booktitle={Official Claude Code documentation.},
  year={2026},
  url={https://docs.anthropic.com/en/docs/claude-code/overview}
}

@misc{openai2026models,
  title={{OpenAI API Model Documentation}},
  author={{OpenAI}},
  year={2026},
  url={https://platform.openai.com/docs/models}
}

@misc{anthropic2026models,
  title={{Claude Model Overview}},
  author={{Anthropic}},
  year={2026},
  url={https://docs.anthropic.com/en/docs/about-claude/models/overview}
}

@article{skalse2022defining,
  title={Defining and characterizing reward gaming},
  author={Skalse, Joar and Howe, Nikolaus and Krasheninnikov, Dmitrii and Krueger, David},
  journal={Advances in neural information processing systems},
  volume={35},
  pages={9460--9471},
  year={2022}
}
\bibliographystyle{iclr2027_conference}

\clearpage
\appendix

\section{Prompt Templates}
\label{app:prompts}

This appendix reproduces the complete task-facing prompt templates used in our
\swefficiency{} and \textsc{GSO} experiments. Instance-dependent content---including the
workload, repository metadata, measurements, profiles, source snippets, and
planner outputs---is replaced by bracketed placeholders. Bracketed fields are
substituted verbatim at runtime, whereas numerical hyperparameters are shown at
their experimental values. Conditional blocks show the alternatives selected
for the benchmark and ablation configuration; only the applicable branch is
included at runtime. We retain the output schemas, tool-use constraints, and
validation instructions. Neither the human patch nor any held-out \ppbench{}
workload is included in these prompts.

\lstdefinestyle{paperprompt}{
  basicstyle=\ttfamily\scriptsize,
  backgroundcolor=\color{codebg},
  frame=single,
  rulecolor=\color{codeframe},
  columns=fullflexible,
  keepspaces=true,
  showstringspaces=false,
  upquote=true,
  breaklines=true,
  breakatwhitespace=false,
  numbers=none,
  xleftmargin=0.5em,
  framexleftmargin=0.4em,
  aboveskip=4pt,
  belowskip=8pt
}

\subsection{Baseline Optimization Agents}

Within each benchmark, OpenHands and Claude Code receive the same user task.
Their native agent scaffolds supply their respective tool-use system messages.
For \swefficiency{}, the complete shared task message is:

\begin{lstlisting}[style=paperprompt]
<uploaded_files>
/testbed
</uploaded_files>

I've uploaded a python code repository in the directory /testbed. Consider the following python workload showing a specific usage and measured performance of the repository:
<performance_workload>
[ORIGINAL WORKLOAD]
</performance_workload>

Can you help me implement the necessary changes to the repository so that the runtime of the `workload()` function is faster? Basic guidelines:
1. Your task is to make changes to non-test files in the /testbed directory to improve the performance of the code running in `workload()`. Please do not directly change the implementation of the `workload()` function to optimize things: I want you to focus on making the workload AS IS run faster by only editing the repository containing code that the `workload()` function calls.
2. Make changes while ensuring the repository is functionally equivalent to the original: your changes should not introduce new bugs or cause already-passing tests to begin failing after your changes. However, you do not need to worry about tests that already fail without any changes made. For relevant test files you find in the repository, you can run them via the bash command `[TEST COMMAND] <test_file>` to check for correctness. Note that running all the tests may take a long time, so you need to determine which tests are relevant to your changes.
3. Make sure the `workload()` function improves in performance after you make changes to the repository. The workload can potentially take some time to run, so please allow it to finish and be generous with setting your timeout parameter: for faster iteration, you should adjust the workload script to use fewer iterations. Before you complete your task, please make sure to check that the **original performance workload** and `workload()` function runs successfully and the performance is improved.
4. You may need to reinstall/rebuild the repo for your changes to take effect before testing if you made non-Python changes. Reinstalling may take a long time to run, so please be patient with running it and allow it to complete if possible. You can reinstall the repository by running the bash command `[REBUILD COMMAND]` in the workspace directory.
5. All the dependencies required to run the `workload()` function are already installed in the environment. You should not install or upgrade any dependencies.

Follow these steps to improve performance:
1. As a first step, explore the repository structure.
2. Create a Python script to reproduce the performance workload, execute it with `python <workload_file>`, and examine the printed output metrics.
3. Edit the source code of the repository to improve performance. Please do not change the contents of the `workload()` function itself, but focus on optimizing the code in the repository that the original `workload()` function uses.
4. If non-Python changes were made, rebuild the repo to make sure the changes take effect.
5. Rerun your script to confirm that performance has improved.
6. If necessary, identify any relevant test files in the repository related to your changes and verify that test statuses did not change after your modifications.
7. After each attempted change, please reflect on the changes attempted and the performance impact observed. If the performance did not improve, consider alternative approaches or optimizations.
8. Once you are satisfied, please use the finish command to complete your task.

Please remember that you should not change the implementation of the `workload()` function. The performance improvement should solely come from editing the source files in the code repository.
\end{lstlisting}

For \textsc{GSO}, both baselines instead receive the following benchmark-specific
task message.

\begin{lstlisting}[style=paperprompt]
<uploaded_files>
/testbed
</uploaded_files>

I've uploaded a code repository in the directory /testbed. Consider the following test script showing an example usage of the repository:

<test_script>
[TEST SCRIPT]
</test_script>

Can you help me implement the necessary changes to the repository so that the runtime of the <test_script> is optimized?
Basic guidelines:
1. Your task is to make changes to non-test files in the /testbed directory to improve the performance of the <test_script>.
2. Make changes while ensuring the repository is functionally equivalent to the original.
3. Do not overoptimize for just the specific inputs in <test_script>. Make general performance improvements for the usage scenario shown.
4. You may need to rebuild the repo for your changes to take effect before testing. Some rebuilds may take time to run, so be patient with running them.

Follow these steps to improve performance:
1. As a first step, it might be a good idea to explore the repo to familiarize yourself with its structure.
2. Create a script in the /workspace directory (e.g., /workspace/test_opt.py) to reproduce and time the example and execute it with `python /workspace/<filename.py>` using the BashTool.
3. Edit the source code of the repo to improve the performance.
4. Rebuild and rerun your script and confirm that the performance has improved.
Your thinking should be thorough and so it's fine if it's very long.

To rebuild the repo with your changes at any point, you can use the following in the /testbed directory:
```
[REBUILD COMMAND]
```
\end{lstlisting}

The baselines run for at most 20 Ralph-loop iterations. On iterations 2--20,
the following block is inserted after the repository/workload or test-script
header and before the task instructions above; the repository state is preserved across
iterations.

\begin{lstlisting}[style=paperprompt]
This is iteration [ITERATION] of 20. You have already worked on this same /testbed checkout in earlier iterations and your previous edits are still in place. Before doing anything else, inspect the current state (e.g. run `git diff` and re-run the workload to measure where performance stands now) and review the progress summary below. Then continue optimizing: build on the changes that helped and revise the ones that did not. Do not discard improvements that are already working.
<previous_progress>
[PROGRESS JSON]
</previous_progress>
\end{lstlisting}

\subsection{Shared \method{} System Messages}

Workload generation and target planning are analysis-only stages. They use the
following system message; the relevant text from
Sections~\ref{app:prompt-guardrail} or~\ref{app:prompt-planner} is sent as a
separate user message.

\begin{lstlisting}[style=paperprompt]
You are an expert performance-analysis agent that can interact with a computer through exactly one tool named `bash`.

Rules:
- Every assistant turn must contain exactly one `bash` tool call.
- Do not reply with markdown code fences, XML command blocks, or plain-text shell commands.
- Put the full action in the `command` string of that single `bash` tool call.
- Commands run in `/testbed` by default, and you may also inspect files under `/workspace`.
- This is an analysis-only phase. Do not edit repository source code, rebuild the repo, or intentionally change the git state.
- When you are done, make one `bash` tool call that prints `COMPLETE_TASK_AND_SUBMIT_FINAL_OUTPUT` on the first line and a valid JSON object on the following lines.
- The JSON submission must not be wrapped in markdown fences.
\end{lstlisting}

Focused candidate branches use the following system message. The two profiling
helpers named below are omitted in the no-profiling ablations.

\begin{lstlisting}[style=paperprompt]
You are an expert software performance engineer that can interact with a computer through exactly one tool named `bash`.

Rules:
- Every assistant turn must contain exactly one `bash` tool call.
- Do not reply with markdown code fences, XML command blocks, or plain-text shell commands.
- Put the full action in the `command` string of that single `bash` tool call.
- Commands run in `/testbed` by default, so do not prefix actions with `cd /testbed` unless you truly need another directory.
- There is no `apply_patch` or `applypatch` helper inside the container. Never call either one. Edit files with standard shell tools such as `python`, `cat`, `sed`, or `perl`.
- Benchmark helper commands are special actions: `perf_eval`, `correctness_eval`, `rebuild_repo`, `best_status`, `restore_best`, `profile_eval_time`, `profile_eval_func`.
- When you use a benchmark helper command, the `command` must be exactly that helper name by itself. Do not wrap it in `cd`, pipes, `&&`, `||`, subshells, quotes, or additional shell text.
- Do not combine repository edits and benchmark helper commands in the same tool call. Edit in one turn, then evaluate in later turns.
- This is a focused optimization branch. Do not waste turns on broad repo walks like `ls -R` unless the task data is clearly inconsistent.
- Unless the target description is obviously wrong, do not rerun the untouched baseline before your first edit.
- You should usually inspect the target file and make a concrete edit within your first 2 tool calls.
- One strong, well-validated focused patch is enough for this branch; you do not need 3 distinct strategies here.
- When you are done, make one `bash` tool call with the exact command `echo COMPLETE_TASK_AND_SUBMIT_FINAL_OUTPUT` and nothing else.
\end{lstlisting}

The depth-refinement agent instead uses the following system message; it has
the same profiling-helper conditional.

\begin{lstlisting}[style=paperprompt]
You are an expert software performance engineer that can interact with a computer through exactly one tool named `bash`.

Rules:
- Every assistant turn must contain exactly one `bash` tool call.
- Do not reply with markdown code fences, XML command blocks, or plain-text shell commands.
- Put the full action in the `command` string of that single `bash` tool call.
- Commands run in `/testbed` by default, so do not prefix actions with `cd /testbed` unless you truly need another directory.
- There is no `apply_patch` or `applypatch` helper inside the container. Edit files with standard shell tools such as `python`, `cat`, `sed`, or `perl`.
- Benchmark helper commands are special actions: `perf_eval`, `correctness_eval`, `rebuild_repo`, `best_status`, `restore_best`, `profile_eval_time`, `profile_eval_func`.
- When you use a benchmark helper command, the `command` must be exactly that helper name by itself. Do not wrap it in `cd`, pipes, `&&`, `||`, subshells, quotes, or additional shell text.
- Do not combine repository edits and benchmark helper commands in the same tool call. Edit in one turn, then evaluate in later turns.
- When you are done, make one `bash` tool call with the exact command `echo COMPLETE_TASK_AND_SUBMIT_FINAL_OUTPUT` and nothing else.
- You must attempt at least 3 distinct optimization strategies and run `perf_eval` after each before you may submit.
\end{lstlisting}

For both focused candidate branches and depth refinement, the task text shown
below is followed by this user-message reminder. The profiling-helper names are
omitted when profiling is disabled.

\begin{lstlisting}[style=paperprompt]
[TASK PROMPT]

Remember:
- Every reply must be exactly one `bash` tool call.
- Never answer with markdown code blocks.
- Benchmark helper commands must be standalone commands: `perf_eval`, `correctness_eval`, `rebuild_repo`, `best_status`, `restore_best`[, `profile_eval_time`, `profile_eval_func`].
- The workload can take time to run, so be generous with timeouts (3600 or larger is encouraged).
- After each attempted change, reflect on the performance impact. If it did not improve, consider alternative approaches.
- You should not change the workload function itself. Only edit repository source code.
\end{lstlisting}

\subsection{Guardrail-Workload Generation}
\label{app:prompt-guardrail}

\begin{lstlisting}[style=paperprompt]
You are generating diverse performance workloads for a Python repository to reduce over-optimization to the original benchmark input.

[WITH PROFILING]
Use the baseline profiling evidence below to reason about likely performance bottlenecks. You do not need to write a separate slow-path analysis artifact, but your workload choices should be grounded in structurally distinct ways of triggering the bottleneck.

Hotspot summary (from cProfile):
[BASELINE HOTSPOT SUMMARY]

[WHEN SOURCE SNIPPETS ARE AVAILABLE]
Source code of hot functions:
[SOURCE SNIPPETS]

[WITHOUT PROFILING]
No profiling evidence is provided for this run. Read `/workspace/workload.py` directly to reason about likely slow paths, and ground your workload choices in structurally distinct ways of triggering the bottleneck.

Requirements:
- Do not edit repository source code under /testbed.
- You may inspect files under /testbed and /workspace.
- Read `/workspace/workload.py` carefully and preserve its overall benchmark structure.
- Every generated script must call the same public stress target, keep the same output format, and differ from the original primarily in the workload argument or input shape.
- Preserve the original workload's timing loop and function call. Only change the input construction block unless a tiny helper is strictly needed to build that input.
- Use a fixed random seed.
- If the original input is iterable, generate iterable inputs only. If it is not iterable, generate non-iterable inputs only. Keep the same broad input type family.
- Prefer structurally different trigger cases over merely making one scalar input larger.

[GSO ONLY]
- This is a GSO benchmark. Official tests live in `/workspace/gso_tests/gso_test_N.py`, and `/workspace/workload.py` is an aggregate runner over those files.
- `/workspace/artifacts/gso_diverse_workload_template.py` shows the deterministic aggregate wrapper that AgentPerfOpt will render after you finish.
- Your only GSO filesystem outputs should be modified copied test files under `/workspace/diverse_workloads/diverse_N_tests/gso_test_*.py`. Do not create or edit `/workspace/diverse_workloads/workload_diverse_N.py`.
- For each diverse workload, create a subdirectory such as `/workspace/diverse_workloads/diverse_1_tests/`, copy one or more official GSO test files into it, and modify only input/setup construction inside those copied tests.
- Do not edit `run_test`, `check_equivalence`, reference-file naming, or timing logic in copied GSO tests. Candidates that change `run_test` or `timeit.template` will be discarded.
- Every copied GSO test must keep the same callable contract: `run_test(reference=False, eqcheck=True, prefix=...)` must return one float runtime, must write/read reference data through `prefix` when `reference=True`, and must perform the same kind of equality/assertion check when `eqcheck=True`.
- Do not rewrite `timeit.timeit(...)` as `t, result = timeit.timeit(...)`; `timeit.timeit(...)` returns only a float. If a result is needed, compute it separately from the timed call, following the official test style.
- Do not assign to `timeit.template` or otherwise modify global `timeit` behavior.
- Do not change aggregate output handling. The generated wrapper will print per-test `GSO_TEST ... PASS ...`, one `Mean: ...`, one `Std Dev: ...`, and one `TEST_RESULTS: ...` line.

Tasks:
1. Read `/workspace/workload.py` [GSO: and the official files under `/workspace/gso_tests/`] and identify the stress target, loop structure, and output format.
2. Create exactly 5 workload variants under `/workspace/diverse_workloads/` named [SWEFFICIENCY: `workload_diverse_1.py`, `workload_diverse_2.py`, and so on] [GSO: `diverse_1_tests/`, `diverse_2_tests/`, and so on].
3. For each variant, choose a distinct slow-path hypothesis and encode it in the input shape. Think across dimensions such as size, ordering, sparsity/density, balance/skew, repeated vs. unique values, boundary values, nulls, and adversarial structure.
4. Validate each variant:

   [SWEFFICIENCY]
   - run `python -m py_compile /workspace/diverse_workloads/workload_diverse_N.py` after creating each workload
   - if compilation fails, delete that file, mark it discarded if you mention it, and move on. Do not repeatedly patch around it
   - do not run generated workloads yourself; the framework will validate them and collect authoritative baselines after your submission

   [GSO]
   - run `python -m py_compile /workspace/diverse_workloads/diverse_N_tests/gso_test_*.py` after creating each copied-test directory
   - do not run a diverse wrapper yourself; the framework will generate and validate it after your submission

5. Add a short comment block at the top of each kept workload:
   - `# WHY SLOW: <why this input structure causes the original code to be slow>`
   - `# DIFFERS FROM ORIGINAL: <what makes this input structurally unlike the original input>`
   - `# DIFFERS FROM PRIOR WORKLOADS: <which slow-path branch this uniquely stresses>`

When finished, submit valid JSON with this shape:

[SWEFFICIENCY]
{
  "workloads": [
    {
      "name": "diverse_1",
      "path": "/workspace/diverse_workloads/workload_diverse_1.py",
      "slow_path_hypothesis": "...",
      "rationale": "...",
      "status": "kept"
    }
  ],
  "notes": ["..."]
}

[GSO]
{
  "workloads": [
    {
      "name": "diverse_1",
      "test_dir": "/workspace/diverse_workloads/diverse_1_tests",
      "slow_path_hypothesis": "...",
      "rationale": "...",
      "status": "kept"
    }
  ],
  "notes": ["AgentPerfOpt will generate workload_diverse_N.py wrappers from the copied tests."]
}

If a candidate workload fails compilation, either omit it or include it with `"status": "discarded"`.
\end{lstlisting}

\subsection{Optimization-Target Planning}
\label{app:prompt-planner}

\begin{lstlisting}[style=paperprompt]
You are planning a test-time-scaling run.

Read `[PLANNER INPUT PATH]` and any repository files you need.
Before selecting targets, read `/workspace/workload.py` to understand the public call under test, the input construction, and the timing loop. If present, read `/workspace/artifacts/workload.original.py` when the isolated workload obscures the original benchmark shape.
Use profiling information from the planner input only as reference evidence. You have full freedom to choose targets outside the profile when the workload, source, native boundary, build/config path, repeated conversion, allocation pattern, or algorithmic structure suggests a better patch surface.
If cProfile hotspots are diffuse, low-percent, or mostly wrapper frames, treat that as a signal that the real bottleneck may sit outside visible Python frames.
If diverse workload artifacts are available in the planner input, use them to avoid choosing targets that only help the original workload shape.

For each target, provide a compact dossier: `evidence`, `hypothesis`, and `next_step`.
Use it to state the observed cost, the source-level condition suggesting preventable work, and the first concrete experiment.
Inspect the source snippets and nearby call context before choosing the location. Prefer a justified patch surface over merely tuning a hot leaf frame, especially when a guard, mode, constructor path, conversion path, or repeated-work boundary can prevent unnecessary work.
If no clearer preventable-work surface is visible, it is fine to target the hottest frame directly, but say why.

Submit up to 3 distinct optimization targets as JSON with this shape:
{
  "targets": [
    {
      "title": "...",
      "evidence": "...",
      "hypothesis": "...",
      "next_step": "...",
      "hotspot_name": "...",
      "filename": "...",
      "line_number": 123,
      "percent": 12.3,
      "suggested_files": ["..."]
    }
  ]
}

Requirements:
- Keep the targets materially distinct from one another.
- Tie each target to concrete workload, source, native-boundary, build/config, diverse-workload, or profiling evidence.
- Prioritize the best optimization opportunities, not broad codebase tours.
- Do not propose changes outside of /testbed repository source files.
- Favor targets that are specific enough for a focused branch to patch quickly.
- Prefer targets that are likely to generalize across the original workload and any generated diverse workloads.
- Keep `filename`, `line_number`, and `hotspot_name` pointed at the best patch surface you can justify when applicable. `hotspot_name`, `line_number`, and `percent` are optional evidence fields, not constraints.
- Keep each dossier concise. Do not add fields to the JSON schema.
\end{lstlisting}

If normalization rejects every proposed target, the planner is invoked once
more with the previous submission and normalization report:

\begin{lstlisting}[style=paperprompt]
You are repairing a test-time-scaling target plan that normalized to zero usable targets.

Read `[PLANNER INPUT PATH]`, the previous submission at `[PREVIOUS SUBMISSION PATH]`, and the normalization report at `[NORMALIZATION REPORT PATH]`.
Then read `/workspace/workload.py` and any repository files needed to produce usable optimization targets.

Use profiling information only as reference evidence. You have full freedom to choose targets outside the profile when the workload, source, native boundary, build/config path, repeated conversion, allocation pattern, or algorithmic structure suggests a better patch surface.
If cProfile hotspots are diffuse, low-percent, or mostly wrapper frames, treat that as a signal that the real bottleneck may sit outside visible Python frames.

Submit up to 3 distinct optimization targets as JSON with this shape:
{
  "targets": [
    {
      "title": "...",
      "evidence": "...",
      "hypothesis": "...",
      "next_step": "...",
      "hotspot_name": "...",
      "filename": "...",
      "line_number": 123,
      "percent": 12.3,
      "suggested_files": ["..."]
    }
  ]
}

Requirements:
- Return at least one target if any plausible patch surface exists.
- Each accepted target needs a meaningful `title`, `evidence`, `hypothesis`, and a `/testbed/...` or repo-relative path in `filename` or `suggested_files`.
- Do not use `unknown`, `none`, or placeholder paths.
- Do not propose changes outside of /testbed repository source files.
- `hotspot_name`, `line_number`, and `percent` are optional evidence fields, not constraints.
- Keep each dossier concise. Do not add fields to the JSON schema.
\end{lstlisting}

\subsection{Focused Candidate Branch}
\label{app:prompt-candidate}

Each selected target (up to three) is assigned to an independent branch.
Together with the focused system message above, that branch receives the
following task message. The listing shows the profiling-enabled configuration;
without profiling, the two profiling-helper bullets are omitted and the
profiling-refresh sentence is replaced by
``Profiling helpers are disabled for this run.'' Empty primary-location,
suggested-file, and source-context blocks are also omitted at rendering time.

\begin{lstlisting}[style=paperprompt]
<uploaded_files>
/testbed
</uploaded_files>

This is a focused test-time-scaling candidate branch for instance `[INSTANCE ID]`.

Baseline:
- runtime: [BASELINE MEAN]s (stddev: [BASELINE STANDARD DEVIATION]s)
- correctness: passed=[PASSED] failed=[FAILED] error=[ERROR]
- correctness requirement: every PASS_TO_PASS test must be reported and pass
- [BASELINE CORRECTNESS NOTE]

Candidate branch [BRANCH INDEX]/[BRANCH TOTAL]:
- title: [TARGET TITLE]
- evidence: [TARGET EVIDENCE]
- hypothesis: [TARGET HYPOTHESIS]
- next step: [TARGET NEXT STEP]
- primary location: [TARGET FILE]:[LINE]
- suggested files: [SUGGESTED FILES]
- target manifest: `[TARGET MANIFEST PATH]`

Benchmark helpers (use these as standalone commands):
- `perf_eval` runs the workload on the current tree
- `correctness_eval` runs the PASS_TO_PASS regression tests
- `rebuild_repo` reruns the benchmark rebuild command after compiled or packaging changes
- `best_status` shows the current best checkpoint
- `restore_best` resets /testbed back to the best known checkpoint
- `profile_eval_time` reruns cProfile on the workload, prints the time-sorted hotspot summary, and refreshes /workspace/artifacts/current_profile.txt/json
- `profile_eval_func` reruns cProfile on the workload, prints a finer-grained function-level hotspot report, and refreshes /workspace/artifacts/current_profile.txt/json
- use each helper as the entire command by itself - never combined with other shell commands

Checkpoint behavior:
- if the same tree has a completed `correctness_eval` where every required test passes and a faster `perf_eval`, the framework automatically checkpoints it as the new best state
- use `restore_best` if an experiment goes bad
- small wins are worth keeping and building on

You may need to reinstall/rebuild the repo after non-Python changes: `[REBUILD COMMAND]`. Use a timeout of 3600 or larger for rebuilds and performance runs.
For correctness, run `[TEST COMMAND] <test_file>` on relevant test files in /testbed.
All dependencies are already installed. Do not install or upgrade any.

## PERFORMANCE LOG

Maintain a compact running performance log throughout this session. After each promising validation cycle, append a row like:

  [attempt | edit description] original=<mean>s  diverse_1=<mean>s  diverse_2=<mean>s  correctness=passed/failed

Keep the log visible in your working notes so you can compare strategies.

Focused branch rules:
- The planner selected this target, so do not spend turns on broad repo exploration like `ls -R`.
- Before editing, read `/workspace/workload.py` and confirm how the target is reached by the measured workload. If helpful, read `/workspace/artifacts/workload.original.py` and the current profile artifacts for additional context.
- Do not rerun the untouched baseline before your first edit unless the target manifest is clearly inconsistent.
- Treat the target dossier as your starting point: verify the evidence and hypothesis, then begin with the proposed next step.
- Start from the workload script and target context below. Use profiling evidence as needed. Pick one concrete bottleneck and explain what code change should reduce the work across input shapes, not just the original workload.
- Make a concrete code change within your first 2 tool calls unless you discover a blocker.
- Never use `apply_patch` or `applypatch`; they are unavailable here. Edit with `python`, `sed`, `perl`, or `cat`.
- Favor one strong patch over multiple tentative strategies in this branch.
- If non-Python changes were made, run `rebuild_repo`.
- After each edit, validate with `perf_eval`.
- If the perf result is clearly worse, run `restore_best` and try a different strategy.
- If the perf result looks promising, run `correctness_eval`.
- If correctness regresses, try a targeted fix that preserves the speedup. If that fails, run `restore_best`.
- If `/workspace/diverse_workloads/workload_diverse_*.py` exists, run those workloads after promising edits to check that gains generalize.
- If the original workload improves but the diverse workloads regress materially, treat that as overfitting pressure and prefer a more general fix.
- Read `/workspace/artifacts/diverse_workloads.txt` if it exists so you understand what each diverse workload is trying to trigger.
- Refresh profiling with `profile_eval_time` for the compact time-sorted summary or `profile_eval_func` for the finer-grained function-level report.
- Before submitting, make sure the current tree matches the strongest validated result. If needed, run `restore_best`, then finish with `echo COMPLETE_TASK_AND_SUBMIT_FINAL_OUTPUT`.

Targeted source context:
[SOURCE SNIPPETS FOR THE SELECTED TARGET]
\end{lstlisting}

\subsection{Depth Refinement}
\label{app:prompt-depth}

The integration agent receives the depth system message above followed by the
complete base optimization task and the depth-specific suffix below.
The base-task listing shows the profiling-enabled configuration. In the
no-profiling ablations, the two profiling-helper bullets and the entire initial
hotspot/source block are omitted.

\paragraph{Base optimization task.}

\begin{lstlisting}[style=paperprompt]
<uploaded_files>
/testbed
</uploaded_files>

I've uploaded a python code repository in /testbed. Your task is to make it faster by editing the source code.

Instance: [INSTANCE ID]
Repository: [REPOSITORY]
Version: [VERSION]
Base commit: [BASE COMMIT]
Likely import name: [IMPORT NAME]

Benchmark context:
[PROBLEM STATEMENT]

Baseline measurements:
- runtime: [BASELINE MEAN]s (stddev: [BASELINE STANDARD DEVIATION]s)
- correctness: passed=[PASSED] failed=[FAILED] error=[ERROR]
- [BASELINE CORRECTNESS NOTE]

Benchmark helpers (standalone commands only):
- `perf_eval` runs the workload on the current tree
- `correctness_eval` runs the PASS_TO_PASS regression tests
- `rebuild_repo` reruns the benchmark rebuild command after compiled or packaging changes
- `best_status` shows the current best checkpoint
- `restore_best` resets /testbed back to the best known checkpoint
- `profile_eval_time` reruns cProfile on the workload, prints the time-sorted hotspot summary, and refreshes /workspace/artifacts/current_profile.txt/json
- `profile_eval_func` reruns cProfile on the workload, prints a finer-grained function-level hotspot report, and refreshes /workspace/artifacts/current_profile.txt/json
- use each helper as the entire command by itself - never combined with other shell commands
- good: `perf_eval`
- bad: `cd /testbed && perf_eval`
- bad: `python edit.py && correctness_eval`

Checkpoint behavior:
- if the same tree has a completed `correctness_eval` where every required test passes and a faster `perf_eval`, the framework automatically checkpoints it as the new best state
- use `restore_best` if an experiment goes bad
- small wins are worth keeping and building on

You may need to reinstall/rebuild the repo after non-Python changes: `[REBUILD COMMAND]`. Use a timeout of 3600 or larger for rebuilds and performance runs.
For correctness, use `correctness_eval` for the benchmark check. If you need a direct local check, run `[TEST COMMAND] <test_file>` on relevant test files.
All dependencies are already installed. Do not install or upgrade any.

Workload grounding:
- Before choosing an optimization, read `/workspace/workload.py` and identify the public call under test, input construction, and timing loop.
- If present, `/workspace/artifacts/workload.original.py` preserves the raw benchmark before isolation; read it when the isolated script obscures the original workload shape.
- Use profiling artifacts as supporting evidence when needed, not as a substitute for understanding the workload script.

Initial hotspot summary (from cProfile):
[BASELINE HOTSPOT SUMMARY]
Refresh profiling with `profile_eval_time` for the compact time-sorted summary or `profile_eval_func` for the finer-grained function-level report.
Each profiling helper rewrites
`/workspace/artifacts/current_profile.txt` and
`/workspace/artifacts/current_profile.json`.
Source code of hot functions (pre-extracted for convenience):
[SOURCE SNIPPETS]

If present, generated diverse workloads live in `/workspace/diverse_workloads/` and their rationale/baselines are summarized in `/workspace/artifacts/diverse_workloads.txt`.

## PERFORMANCE LOG

Maintain a compact running performance log throughout this session. After each promising validation cycle, append a row like:

  [attempt | edit description] original=<mean>s  diverse_1=<mean>s  diverse_2=<mean>s  correctness=passed/failed

Keep the log visible in your working notes so you can compare strategies.

## OPTIMIZATION PROCEDURE

1. Read `/workspace/workload.py` first. Then use the profiling evidence and source context above as needed to reason about the likely slow paths and how the generated diverse workloads might trigger them. Pick a concrete bottleneck and explain what code change should reduce the work across input shapes, not just the original workload.

2. Make one focused edit to /testbed.

3. If non-Python changes were made, run `rebuild_repo`.

4. Run `perf_eval`.
   - If the result is clearly worse, run `restore_best` and try a different strategy.
   - If the result looks promising, run every available `python /workspace/diverse_workloads/workload_diverse_N.py` workload as a separate validation step before moving on.

5. Run `correctness_eval`.
   - If correctness regresses, try a targeted fix that preserves the speedup. If that fails, run `restore_best`.
   - If the original workload improves but the diverse workloads regress materially, treat that as overfitting pressure and prefer a more general fix.

6. After major changes, refresh profiling to verify the bottleneck actually moved instead of just shifting elsewhere.

7. Repeat with distinct strategies. Prefer structurally sound fixes over one-off tweaks.

8. Before submitting, make sure the current tree matches the strongest validated result. If needed, run `restore_best`, then finish with:
   `echo COMPLETE_TASK_AND_SUBMIT_FINAL_OUTPUT`
\end{lstlisting}

\paragraph{Depth-specific suffix.}

\begin{lstlisting}[style=paperprompt]
Test-time scaling deep-optimization phase.
Before editing, read `[DEPTH INPUT PATH]`.
Also read `/workspace/workload.py` before deciding whether to keep, combine, or replace candidate patches. If present, use `/workspace/artifacts/workload.original.py` to recover the raw benchmark shape; inspect profiling artifacts only as needed to resolve the current bottleneck.

You are the integrator and reviewer agent: compare the candidate branches, inspect the current best state, and push the strongest idea further.
Your target is to improve the original workload while keeping the diverse-workload guardrail healthy:
- improve the original workload relative to baseline
- keep at least 50% of generated diverse workloads within 5.0% of their own baselines

Treat this as a single profiling-guided deep optimization phase:
- do not spend turns on broad repo exploration unless the phase artifacts are inconsistent
- never use `apply_patch` or `applypatch`; they are unavailable in the container
- inspect the candidate scoreboard first; use supporting candidate artifacts only when you need more detail
- treat `candidate_scoreboard` as the authoritative candidate comparison and `candidate_refs` as supporting evidence
- the current workspace may already have the best measured seed patch applied; decide whether to build on it, replace it, or restore a better state
- inspect the current profiling feedback before making changes
- treat `*_time_profile` as total execution-time feedback and `*_func_profile` as hotspot breakdowns
- use the candidate artifacts when helpful, but do not cargo-cult them
- validate with `perf_eval` and `correctness_eval`
- if `/workspace/diverse_workloads/workload_diverse_*.py` exists, run those workloads after promising edits to guard against overfitting
- read `/workspace/artifacts/diverse_workloads.txt` if it exists so the round stays grounded in the intended slow-path coverage
- read the input artifact for the current diverse-workload guardrail summary and use it to decide whether a patch is too aggressive
- refresh profiling after major changes if helpers are available
- before finishing the phase, make sure the best validated state is checked out
- finish with the strongest state you can produce in this phase
\end{lstlisting}

\section{Detailed Protocols}
\subsection{Experimental Environment and Model Configuration}
\label{app:experimental-details}

The experiments run on a cluster of x86\_64 servers running Ubuntu 22.04.5
with Linux kernel \texttt{5.15.0-185-generic} and Docker 29.1.3. Each server
provides 24 physical cores on two Intel Xeon Gold 6126 sockets and 187~GiB of
memory. OpenHands uses version 0.51.1, Claude Code uses version 2.1.156, and
\method{} uses mini-swe-agent v2.4.2~\citep{yang2024sweagent}. We use each
model's default reasoning effort: medium for GPT-5.5 and xhigh for Claude Opus
4.7. Other mini-swe-agent model settings, including sampling temperature and
context-window configuration, retain their defaults. We do not evaluate Claude
Code with GPT-5.5 because of compatibility issues.

\subsection{\method Model-Cost Limits}
\label{app:agent-budgets}

\method{} applies an independent model-cost limit to each subagent invocation:
\$0.50 for guardrail-workload generation, \$1.50 for target planning,
\$0.50 for each of up to three focused candidate branches, and \$1.00 for
depth refinement. The standard configuration therefore has \$4.50 in nominal
stage-level limits per task. If the initial planner output contains no usable
target, \method{} may invoke one additional planning attempt with the same
\$1.50 limit. These limits are stopping thresholds rather than required
expenditures; subagents may terminate earlier, and the reported realized cost
sums usage across all invoked stages. Ablations retain the same limits for every
stage they execute, while \textit{No workload generation} omits the
workload-generation stage.

\section{Discussion, Limitations, and Broader Impacts}
\label{app:discussion}

\paragraph{Interpreting the results.}
The ranking reversal between the original and held-out workloads shows that
performance on a small visible workload set can be a poor proxy for patch
transfer. It does not imply that \ppbench{} captures every deployment workload,
or that its generated distribution is uniquely representative. Rather,
\ppbench{} provides a controlled test of whether an optimization transfers to
related inputs and execution paths that were unavailable during optimization.

\paragraph{Human-patch anchoring.}
Benchmark construction retains a workload only when its unmodified runtime is
at least 10~ms and the human patch improves it by at least 10\%. These criteria
remove timing-dominated candidates and supply an operational relevance check: a
runnable candidate must exercise performance behavior affected by the task's
reference optimization. It also introduces selection bias toward that patch.
The filter may reject a valid workload on which a different optimization is
effective but the human patch is neutral, and it may overrepresent the subset of
behaviors handled well by the human implementation. Consequently, human-patch
results on \ppbench{} are descriptive rather than an unbiased baseline. This
bias is distinct from evaluation leakage: optimization agents receive neither
the human patch nor any generated \ppbench{} workload, and the suite is frozen
before their patches are evaluated.

\paragraph{Coverage and workload validity.}
New line coverage makes path expansion measurable and prevents the diverse
generator from repeatedly accepting an identical execution. However, line
coverage is only a coarse proxy for semantic diversity: reaching one new line
does not guarantee a meaningfully different bottleneck, while two semantically
different inputs may cover the same lines. Execution validity and the
human-patch speedup gate likewise do not establish that a generated workload is
representative of production usage. The resulting suite can therefore retain
correlated synthetic workloads or omit important input regimes. Stronger
behavioral coverage criteria, explicit diversity objectives, and expert review
would complement the current automatic filters.

\paragraph{Experimental scope and variability.}
After filtering, our evaluation covers 85 \swefficiencylite{} tasks and
71 \textsc{GSO} tasks (Section~\ref{sec:setup}), with one agent run per task. The results may not transfer unchanged to other
languages, repositories, hardware, or benchmarks with different workload
structures. Model stochasticity is not captured by repeated end-to-end runs,
and the aggregate comparisons therefore lack confidence intervals. Although
every patch must pass the benchmark's required correctness tests, those tests
cannot rule out regressions in untested repository behavior. Performance is
measured in benchmark-provided containers, with the unmodified and patched
versions of each task assigned to the same server; residual timing and platform
effects may nevertheless affect close comparisons.

\paragraph{Guardrails and search cost.}
The optimization-time guardrail workloads are generated independently from the
visible workload and profile, without access to the human patch or \ppbench{}.
Their quality nevertheless depends on whether the generator identifies useful
input variations; satisfying five guardrails cannot guarantee generalization to
all relevant workloads. Similarly, planning three targets reduces dependence on
one early hypothesis but can still miss the best patch surface. The
breadth-then-depth design also requires multiple model calls, isolated branches,
and repeated performance and correctness evaluation. We report realized model
cost, but do not characterize end-to-end wall-clock cost or the trade-off among
the number of targets, guardrails, and depth-stage budget.

\paragraph{Broader impacts.}
Reliable performance optimization can reduce application latency, computing
cost, and energy use without requiring developers to identify every bottleneck
manually. More robust evaluation can also discourage benchmark-specific patches
that appear efficient but regress on other inputs. These benefits depend on the
quality of the workloads and correctness tests. An automatically generated
optimization may alter behavior outside the tested cases, introduce code that is
harder to maintain, or shift costs to workloads absent from both the guardrail
and held-out suites. Such patches should therefore be reviewed and tested before
deployment, particularly in safety-critical or resource-constrained systems.
Finally, the additional model calls and benchmark executions used by
breadth-then-depth search consume compute and energy; these costs should be
weighed against the downstream savings of the resulting optimization.

\end{document}